\documentclass[11pt,a4paper]{article}

\usepackage[utf8]{inputenc}
\usepackage{amsmath,amssymb,amsfonts} 
\usepackage{graphicx}               
\usepackage{booktabs}               
\usepackage{hyperref}                
\usepackage[margin=1in]{geometry}    
\usepackage[most]{tcolorbox}
\usepackage{xcolor}
\usepackage{tikz}
\usepackage{fancyhdr}
\usepackage[numbers,compress]{natbib}
\usepackage{float}
\usepackage{fancyhdr}
\fancypagestyle{firstpage}{
    \fancyhf{}%
    \fancyfoot[C]{%
        \rule{0.9\textwidth}{0.4pt}\par
        \vspace{3pt}%
        \parbox{0.9\textwidth}{%
            \centering
            \small
            \textbf{Keywords:}
            Adaptive networks, Coupled Phase oscillators,
            Distance-dependent plasticity, Phase synchronization, Saddle-Node Bifurcation, Hysteresis.
        }%
    }%
}

\title{\textbf{ Saddle Node Bifurcation and Abrupt De(synchronization) in Distance-Dependent Adaptive Coupled Oscillators}}

\author{
    Amod Rai, Mitanshu Sukhwani, Payal, Aradhana Singh\textsuperscript{*}\\[2pt]
    \textit{Department of Physics}\\[1pt]
    \small
    \textcolor{blue}{\textit{
    Indian Institute of Science Education and Research, Tirupati,
    Andhra Pradesh 517619, India}}\\[4pt]
}

\date{\today}

\begin{document}
\maketitle
\thispagestyle{firstpage}  

\begin{abstract}\noindent  We study synchronization in a network of phase-coupled oscillators with distance-dependent adaptation (DDA). We find that DDA in a network may stabilize the synchronized state and the steady weights, up to a critical value of the adaptation strength, after which a saddle-node bifurcation of steady link weights destabilizes the synchronized state. By reversing the dynamics and increasing the adaptation strength, the transition from desynchronization to synchronization is achieved via either the saddle-node bifurcation or the homoclinic bifurcation of cycles. The link weights in the synchronized state follow the strength of adaptation; under power-law adaptation, they also decay similarly. Moreover, in a network, when node pairs have different distances, multiple such discrete transitions happen. In a larger network with heterogeneous link lengths, the transition from the global synchronization to a completely desynchronized state occurs via Bellerophon states, a previously reported phenomenon associated with the Chimera states.
Additionally, the distance distribution plays a role. In a spatial small-world network, where shorter links are more likely, the synchronized dynamics persist with weaker adaptation than in a network with randomly distributed link lengths. To summarize, we show that the DDA affects the dynamics of coupled oscillators distributed in space, mimicking the spatial distribution of most real-world adaptive systems, such as the brain. 

\end{abstract}

\section{Introduction}

 Real-world networks are complex, and feedback between their structure and dynamics, known as adaptation, further complicates them \cite{AdaptationRP}. Brain networks are examples of such networks, in which interplay between dynamics and structure allows the brain to be plastic \cite{kolb2010factors}. The structure of the system can be represented as a network, consisting of nodes and links (edges). Dynamics could be any variable of the system; for the brain, it could be the rhythmic bursts of electrical firing and associated potentials. In adaptive systems, when dynamics change, the structure changes by changing the connection weights based on the strength of adaptation. The strength of adaptation may vary based on the distance between entities, with those that are farther apart adapting less effectively than those that are closer together, something that is very well noticed in most spatial networks, such as brain and transport networks; the closer brain regions/places may tend to have better connectivity than the farther ones, with the existence of exceptions \cite{Spatial_Network_Paper, DistanceDepedentConnectivity, BrainNetworkEconomy}. 
 
\noindent The fundamental phenomenon underlying adaptation is synchronization, in which different units of a system can achieve a common rhythm based on the strength of their connectivity \cite{RosllerWork,ghoshSynchronized,synchronizationState}. The synchronized units can maximize their link weights, whereas the anti-phase-synchronized units change the sign of their link weights. Moreover, adaptation can enhance/suppress synchronization, or yield hierarchical clusters based on the adaptation and learning rate \cite{EnchanedSynchronization, aoki2009coevolutionPaper, seligerPlasticity, niyogi2009learning, HierarchyFrrquecnyCluster,bernerMulticlusters}. The route to synchronization in the presence of adaptation could be different from non-adaptive systems, and the same system in the presence of adaptation can give rise to the first-order phase transition  \cite{explosiveSynBocalleti}. Besides affecting the system's dynamics, adaptation also shapes the network itself, giving rise to a modular or scale-free distribution of connections in different scenarios \cite{SpatialConsAdaptive, AdaptationShapeNetwork}. 
 \noindent  Several models mimic the learning driven by the feedback between structure and dynamics observed in brain networks \cite{Model_Paper,berner2023adaptive}. One of the simplest models is Hebbian learning,  which suggests that neurons that fire simultaneously tend to develop stronger connectivity \cite{hebb2005organization}. 
 In this work, we use Hebbian learning along with the DDA.  The DDA has previously been studied by considering different rules for the closer and distant node pairs, showing that long-range connections can either support or destroy synchronization, depending on the phase lag \cite{HetrogeneousAdaptation}. However, the nature of the synchronization transition and the change in dynamics remain unexplained. Moreover, the synchronized dynamics and its propagation remain unexplored when the DDA rule is global and mimics the fundamental scaling law found in nature \cite{StreetNetwork}. We seek a more general approach to exploring the DDA in coupled oscillators by making it power-law-scaled with the system size. 

\begin{figure}[t!]
 \centering
\fbox{\includegraphics[width=0.96\textwidth]{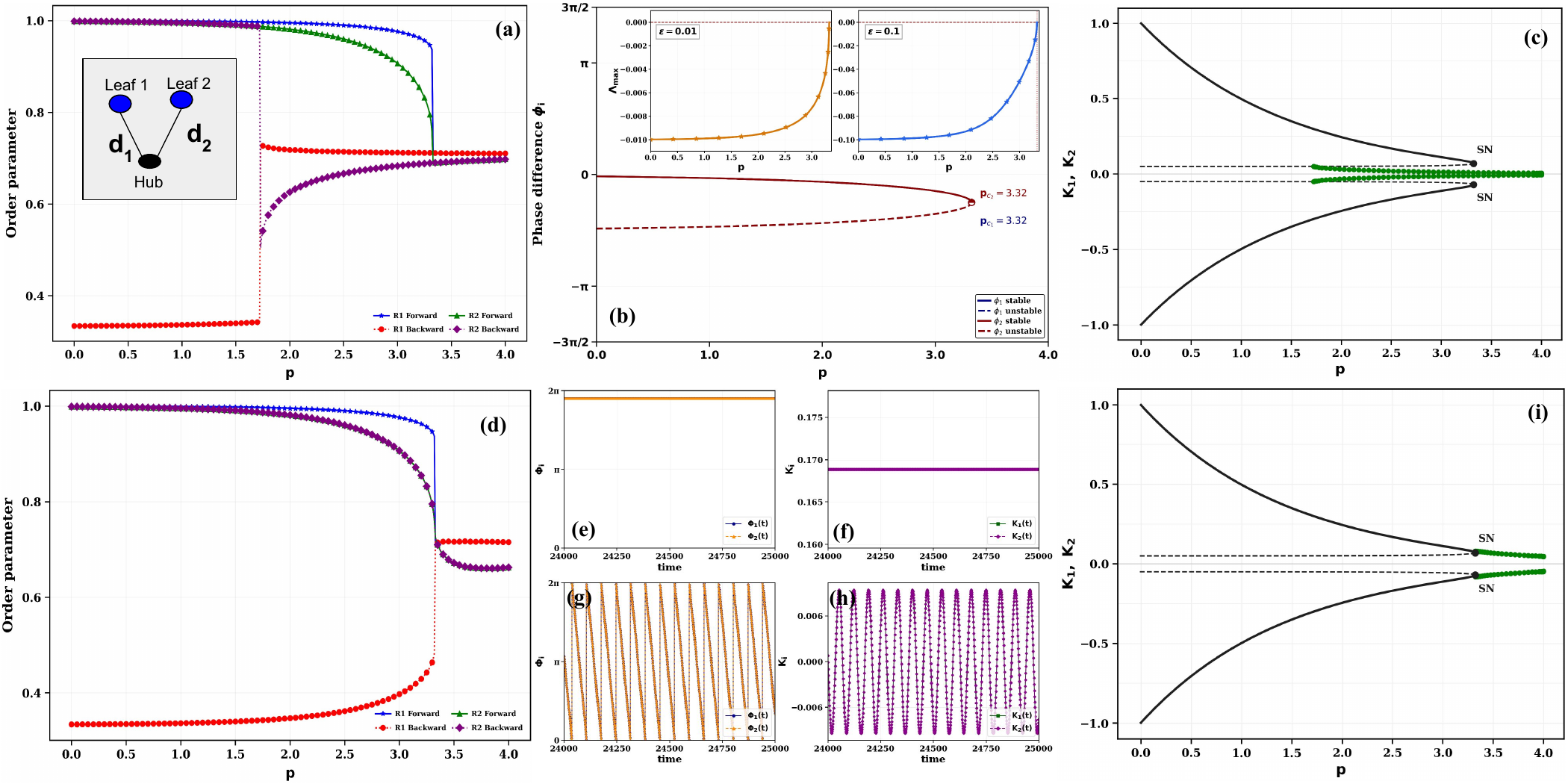}}
 \caption{\textbf{Synchronization and link weight stability analysis for the equidistant nodes in a star network.} The schematic shows the star network considered, with the distance between the nodes $d_{1}= d_{2} = 2$, and intrinsic frequencies ($\omega_i$) being $ 1$ (hub) and $1.1$ (leaf nodes), so $\Delta\omega=0.1$. Moreover, for all plots, $C=1$. (a, d) plot the order parameters $R_1$ and $R_2$ for forward and backward sweeps of $p$ at $\epsilon=0.01$ and $\epsilon=0.1$, respectively.
(b) plots the stable/node (solid) and unstable/saddle (dashed) phase differences merging in a SN bifurcation at $p_c=3.32$. The insets in (b) plot the largest eigenvalue ($\Lambda_{\max}$) of the Jacobian for the synchronized state mentioned in eq.\eqref{Jacobian} for $\epsilon=0.01$ and $\epsilon=0.1$. (c, i) plots bifurcation diagrams for the weights $K_i$ at $\epsilon=0.01$ and $\epsilon=0.1$, respectively: black solid (dashed) lines correspond to the stable (unstable) locked states, and the green circles show the stable oscillating state. Here, SN marks the saddle-node. For $\epsilon=0.01$, the drifting orbit ends in a homoclinic bifurcation (HB) at $p_b\approx1.72$, giving hysteresis; for $\epsilon=0.1$, it ends at the saddle-node, and there is no hysteresis. (e, f) plot the time series of $\phi_i$  and $K_{i}$ for $p=1.5$, and (g, h) plot the oscillating states for $p=3.5$. (b) is generated using the stability analysis performed; the $\phi$ values plotted are for the values of the link strength from eq.\eqref{eq:K01_explicit} and finding the largest eigenvalue of the Jacobian in eq.\eqref{Jacobian}. (c) is plotted using the software Auto~\cite{XPPAUTBook}.}
    \label{Fig-equal-3nodes}
\end{figure}

\noindent When discussing nodes distributed in space, there are many possible approaches. The simplest case could be randomly distributed lengths; however, more practical would be the case where closer nodes tend to have better connectivity, i.e., a right-skewed link-length distribution. Such networks are widely known as spatial small-world networks \cite{StreetNetwork}. We study both of these, the random and small-world network cases. Moreover, using a small star network of $3$ nodes, we analytically study two cases: (i) Equal length of the two connections (ELC), and (ii) unequal length of the two connections (ULC) to understand the synchronization transition analytically. 
The exponent of this power-law of the DDA rule controls the strength of adaptation, with a higher one corresponding to a lower strength of adaptation. We show that the dynamics depend on the strength of adaptation, with lower strength destabilizing the synchronized states and the connection weights. In the case of ELC, we find that a change in the exponent above a critical value causes an abrupt transition from the synchronized to the desynchronized state, which is associated with the saddle-node bifurcation  \cite{strogatzBook} in the fixed-state behavior of the weights. The strength of connections in the synchronized regimes scales with the strength of adaptation. In the case of (ULC), the transition from synchronization to desynchronization remains abrupt but with a smaller jump, followed by the next abrupt change in the order parameter, ultimately resulting in a desynchronized state. We show analytically that this occurs because the fixed-point behavior of the link weights of the farthest nodes ceases to exist at a higher adaptation strength than that of the link weights of the closer nodes, causing multiple discrete jumps from the globally synchronized state to the desynchronized state.  In a large network with the random/power-law distribution of the link lengths, many abrupt transitions to desynchronized states are also associated with the Bellerophon state, a previously reported state where the oscillators split into clusters, and each cluster moves with its own effective frequency, different from that of the other clusters; inside a cluster, the oscillators' phases and instantaneous frequencies differ from one another ~\cite{bullerophonestate}. 
 


 \begin{figure}[t!]
    \centering
    \fbox{\includegraphics[width=0.96\textwidth]{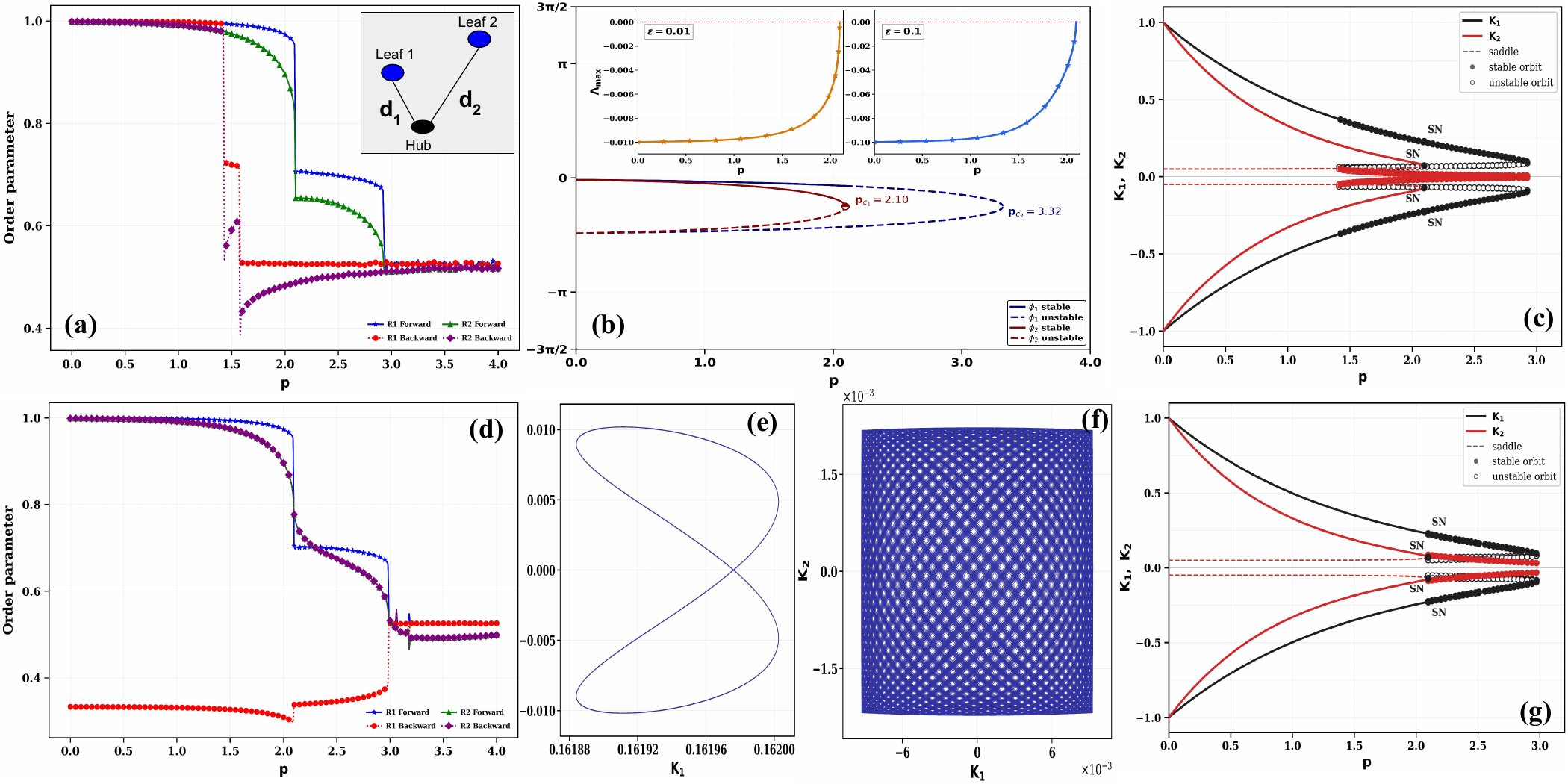}}
\caption{\textbf{Synchronization and link weight stability analysis for the non-equidistant nodes} The schematic shows a $ 3$-node star network considered, with the unequal link lengths,  $d_1=2$ and $d_2=3$.  The other network parameters and figure descriptions remain the same as provided in Fig.~\ref{Fig-equal-3nodes}, except that the phase-space plots of $K_1$ and $K_2$ (e, f)  here are for $p=2.5$ and $p=3.5$, respectively.}
    \label{Figure-3nodes-unequal}
\end{figure}

 \begin{figure} [h!]
 \centering
\fbox{\includegraphics[width=0.96\textwidth, height=7cm, keepaspectratio]{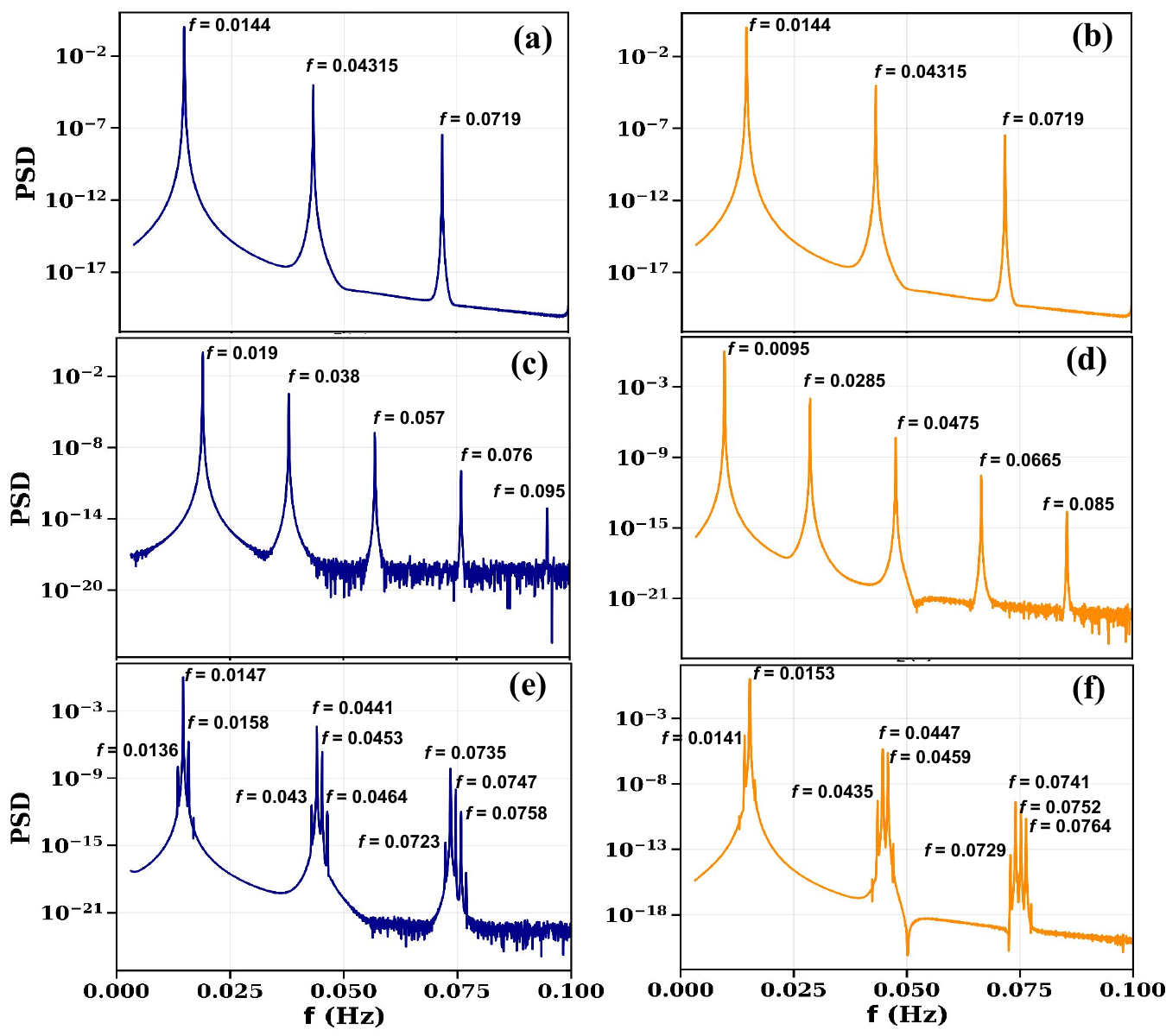}}
 \caption{\textbf{Spectral Analysis of the adaptive coupling $K_1(t)$ and $K_2(t)$ time series.} The left (right) panel displays the power spectrum of the time series of the link weights $K_1$ ($K_2$). (a, b) plots for the equal link lengths case at $p = 3.5$, showing the fundamental peak  $f_0 = 0.0144$ and its harmonics, consistent with the fixed periodic dynamics obtained in the bifurcation plot in Fig. ~\ref{Fig-equal-3nodes}. (c-f) are for the unequal length case, (c, d) being for $p = 2.5$, where the closer leaf node having small-amplitude oscillation remains phase-locked with the hub node. The shorter link's weight power spectra exhibit the fundamental frequency $f_0 = 0.0190$, with its 4 clear weak harmonics. Whereas for the far-oscillating node, the main peak is $f_0 = 0.0095$, along with its 4 odd-multiple harmonics, weaker but clear peaks, agreeing with the phase plot in Fig.~\ref{Figure-3nodes-unequal}(e) and the bifurcation plot in Fig.~\ref{Figure-3nodes-unequal}(c), which exhibit stable periodic oscillations. 
The plots (e,\,f) for $p=3.5$ show a more complex case with sidebands alongside the harmonics of the fundamental frequency. For all the plots, we fix the learning rate $\varepsilon = 0.01$. }
    \label{Fig-Power_Spectra}
\end{figure}

\begin{figure} [t!]
    \centering
    \fbox{\includegraphics[width=0.96\textwidth]{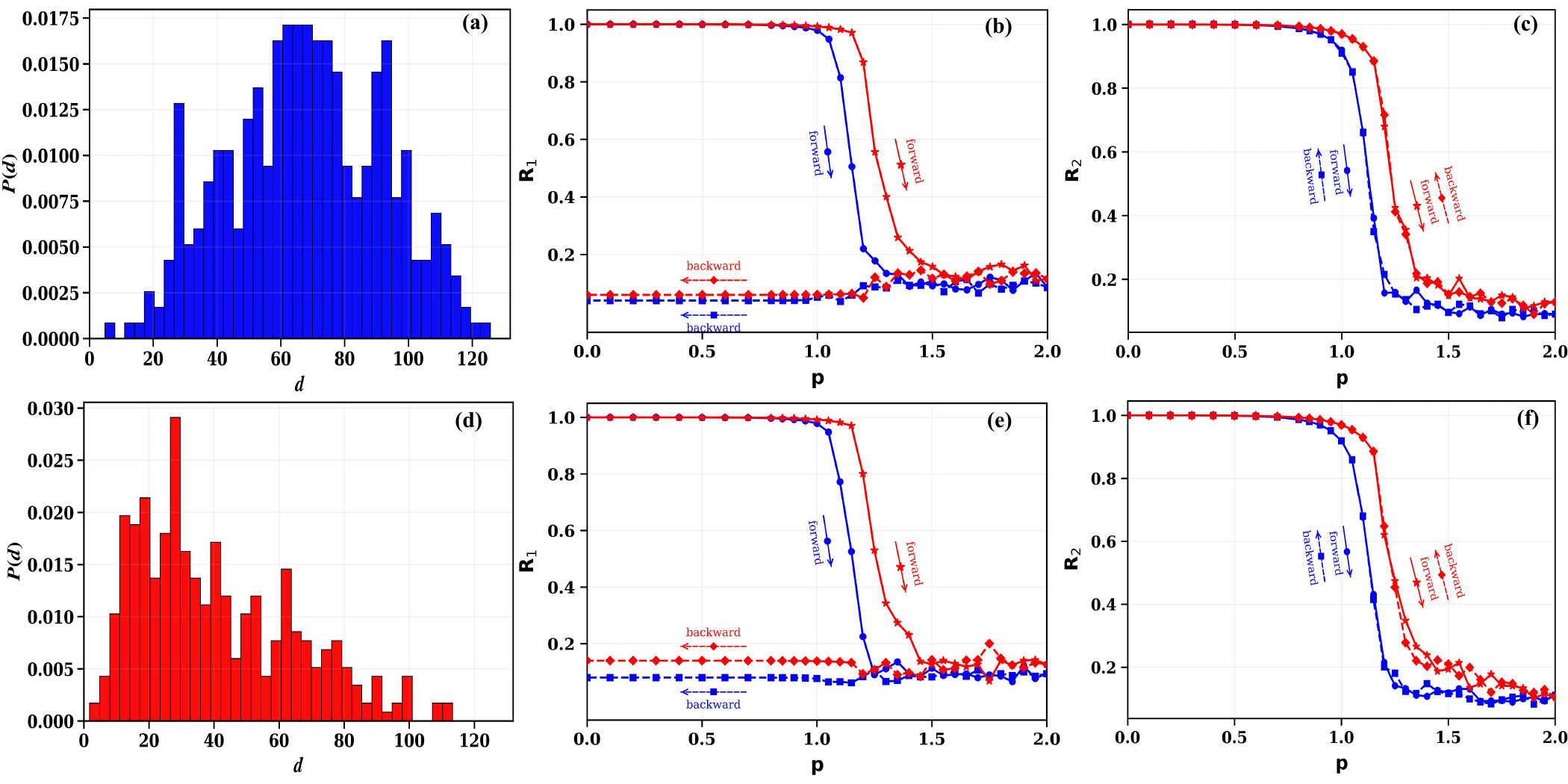}}
    \caption{\textbf{Synchronization dynamics of a Random network (RN) and small-world network (SWN).}  In all panels, blue denotes the random network and red the small-world network. (a, d) plot the link distance distribution for the RN and SWN, respectively. (b, c) Order parameters $R_1$ and $R_2$, respectively, as functions of the distance exponent $p$ in the slow-learning regime ($\varepsilon=0.01$). Solid lines show the forward sweep (blue filled circles for RN, red stars for SWN), and dashed lines show the backward sweep (blue squares for RN, red diamonds for SWN). (d  Distribution of connection lengths $d$ between connected node pairs for the random and small-world networks. (e, f) Variation of the order parameters $R_1$ and $R_2$, respectively, with $p$ during forward and backward sweeps in the fast-learning regime, using the same color and marker scheme as in (b, c). For all the plots, $N=100$, and the average degree  (average number of links per node) $\langle k\rangle = 7.54$.}
    \label{Combined_Synchronization_Dynamics}
\end{figure}

\section{Model}
\label{sec:model}
We consider an adaptive extension of the Kuramoto model in which the coupling between the oscillators evolves dynamically with their relative phase, following a Hebbian-like learning principle, which is given as follows \cite{seligerPlasticity, niyogi2009learning} :
\begin{equation}
\frac{d\theta_i}{dt}
=
\omega_i
+
\frac{C}{k_i}
\sum_{j=1}^{N}
K_{ij}(t)
\sin\left(\theta_j-\theta_i\right),
\label{eq:adaptive_kuramoto1}
\end{equation}
\begin{equation}
\frac{dK_{ij}}{dt}
=
\epsilon
\left[
\alpha_{ij}
\cos\left(\theta_i-\theta_j\right)
-
K_{ij}
\right],
\label{eq:adaptive_coupling2}
\end{equation}
where $\theta_i$, $\omega_i$, and $k_i$ denote the phase, natural frequency and degree of the $i$-th oscillator, respectively. $K_{ij}(t)$, and $\alpha_{ij}$ represents the time-dependent coupling strength between oscillators $i$ and $j$ and it's strength of adaptation respectively. $\epsilon$ is the learning rate.
We consider the plasticity rule that includes both the network topology and the spatial distance between the connected oscillators, and incorporate it; we consider the strength of adaptation as follows:    
\begin{equation}
    \alpha_{ij} = \frac{A_{ij}}{d_{ij}^{p}}, 
\end{equation}
where $A$ denotes the adjacency matrix, with the elements $A_{ij} = 1 $ when oscillators $ i$ and $ j$ are connected, and $A_{ij} = 0 $ otherwise.  $d_{ij}$ represents the distance between the oscillators $i$ and $j$ embedded in Euclidean space and $p$ is the exponent controlling the strength of adaptation. We consider the geometry of the space to be a unit cube, with the nodes randomly distributed in it. The distance between a pair of nodes ($d_{ij}$) lies between $0$ and $1$, so we rescale it to ensure the minimum distance is greater than $1$, for a consistent role of the exponent in shaping the strength of adaptation.  
For $p = 0$, the plasticity is independent of the spatial separation, and increasing $p$ suppresses the strength of the adaptation based on the distance between oscillator pairs. All the networks we consider in the study, whether small or large, are undirected ($A_{ij} = A_{ji}$). For the larger network, we consider two cases: (i) random inter-connectivity following the Erdős--Rényi model \cite{Barabasi2016}; for a mean degree $\langle k\rangle$, the connection probability of the Erdős--Rényi network is chosen as $P_{\mathrm{link}}=\langle k\rangle/(N-1)$, where $N$ is the total number of oscillators.

\noindent Additionally, since $K_{ij}$ is itself a dynamical variable, its initial value also needs to be specified; here, we chose the initial value of $K_{ij}(0) = {\frac{A_{ij}}{d_{ij}^{p}}} $, and therefore,  for the unconnected pair of nodes $K_{ij}(0)=0$, and the connected pairs are initialized according to their spatial separation. In our numerical simulations, we integrate the coupled equations using the fourth-order Runge–Kutta (RK4) method over a total simulation time of $T = 25000$ with a step size of $\Delta t = 0.01$. To quantify synchronization in the collective dynamics of the oscillator population, we calculate the first- and second-order Daido order parameters, given as follows: 
 \begin{equation}R_m(t)
= \frac{1}{N}
\sum_{j=1}^{N}
e^{i m \theta_j(t)},
\label{eq:order_parameter}
\end{equation}
where, $m = 1, 2$, gives the first and second harmonics, respectively. The first harmonic ($m=1$) is the classic Kuramoto order parameter that quantifies global synchronization, and the second harmonic ($m=2$) quantifies the two-cluster state. There are three extreme cases in the coupled dynamics based on the parameters defined: (i) When $R_1 = 1$, this indicates global synchronization, and in this case, $R_2$ will always be high. 
(ii) When $R_2 \approx 1$ but $R_1 = 0$, this corresponds to two anti-phase synchronized clusters. In our systems, within-cluster connections have positive weights, while between-cluster connections have negative weights.  (iii) When $R_2 \approx 0$ and $R_1 \approx 0$, the system is in a desynchronized state.  The intermediate values of these parameters (between 0 and 1) correspond to a multi-cluster state or unequal cluster sizes in the two-cluster state.

\section{Results and Discussion}
\label{sec:results}
 \noindent   
 \noindent We start with the DDA for coupled phase oscillators mentioned above, using a three-node star network with one hub and two peripheral nodes, called leaf nodes. The aim in choosing this network is to provide the simplest structure that allows us to examine how DDA affects the stability of the synchronized state and link weights. Here, the hub interacts with both leaf nodes, and the leaf nodes do not interact with each other. So, we have two kinds of network schemes depending on the distance from the leaf node to the hub node: (i) {\bf ELC:} $d_{1} = d_{2}$ (schematic in Fig.~\ref{Fig-equal-3nodes}), where $d_{1}$ and $d_{2}$ are the distances from the hub to one leaf node and another leaf node, respectively, and (ii) {\bf ULC:} $d_{1} \neq d_{2}$ (schematic in Fig.~\ref{Figure-3nodes-unequal}). In both cases, we consider leaf nodes with the same natural frequency $\omega_{l}$ and the hub node with a different natural frequency $\omega_{h}$ to assess the impact of DDA purely. 
 \vspace{0.2 cm}

\noindent {\bf Analytic study of the synchronized state:} The popular approach to studying the stability of phase locking in coupled Kuramoto oscillators using mean-field methods identifies the coupling strength at which the non-synchronized state becomes unstable, and synchrony emerges \cite{strogatz}. However, in the adaptive coupled oscillator case, where the weights also change with phase, the linear stability analysis, being a general approach, can be used. Thereby, we study the stability of the synchronized state by examining the growth of perturbations in the transverse manifold and the stationary weights. We define the phase difference variables as follows; 
\begin{align*}
    \phi_i &= \theta_\text{hub} - \theta_{\text{leaf}{i}} .
\end{align*}
In the case of a three-node star network, with $\theta_1 = \theta_\text{hub}$, $\theta_2 = \theta_{\text{leaf}{1}}$, and $\theta_3 = \theta_{\text{leaf}{2}}$, $\dot {\phi_1} = \dot{\phi_2} = 0$ indicates synchronized dynamics. Synchronized dynamics associated with this state encompass all constant relationships between the phases and correspond to the synchronization order parameter $R_2$ taking its highest value, $1$. We ignore the third difference variable, $\phi_3 = \theta_2 - \theta_3$, considering it is taken care of by the transitivity property of the synchronization. Moreover, from our numerical observations, global synchronization is always associated with steady link weights, so the overall dynamics that need to be studied for finding the basin of stability of the synchronized state reduce to the following set of equations (using eqs.\eqref{eq:adaptive_kuramoto1} and~\eqref{eq:adaptive_coupling2}):

\noindent \begin{align}
\dot{\phi}_i
&=
-\Delta\omega
-\frac{C}{2}
\left[
K_{1}\sin\phi_1+K_{2}\sin\phi_2
\right]
-C K_{i}\sin\phi_i,
\notag \\
\dot{K}_{i}
&=
\epsilon\left[
\alpha_i\cos\phi_i-K_{i}
\right], \qquad i=1, 2.
\label{eq:K02_dynamics}
\end{align}

\noindent Here, $K_1$ and $K_2$ are is the link weights between nodes at distances $d_1$, $d_2$, respectively, and $\alpha_1$ and $\alpha_2$ are the adaptation strength of these two links (see the schematic in Fig.~\ref{Fig-equal-3nodes}). $\Delta \omega = \omega_h-\omega_\text{leaf}$.  
For a synchronized state ($\mathbf{X}= (\phi_1^*, \phi_2^*, K_1^*, K_2^*)^T$), the phase differences and adaptive coupling strengths are constant in time, and therefore correspond to the following:
\begin{equation}
\dot{\phi^*_i}= \dot{K^{*}_i}=0,
\label{eq:steady_state_conditions1}
\end{equation}
Further, we consider the simplest case of  $C=1$, for which the above equations reduce to the following equations:
\begin{align*}
K_{i}^{*}
&=\alpha_i\cos\phi_i^{*}, \\
sin\phi_i^*
&=
\frac{\Delta \omega}{2K_i}, \qquad i=1, \,2.
\label{eq:phi1_solution}
\end{align*}

\noindent Substituting these expressions into the identity;
\(\sin^2\phi_i^*+\cos^2\phi_i^*=1\), we obtain:
\begin{equation}
K_{i}^*=
\alpha_i
\sqrt{
\frac{1+\sqrt{1-\left(\frac{\Delta\omega}{\alpha_i}\right)^2}}{2}
}, \qquad i=1,2.
\label{eq:K01_explicit}
\end{equation}

\begin{figure}[t!]
 \centering
\fbox{\includegraphics[width=0.96\textwidth, height=0.56\textwidth]{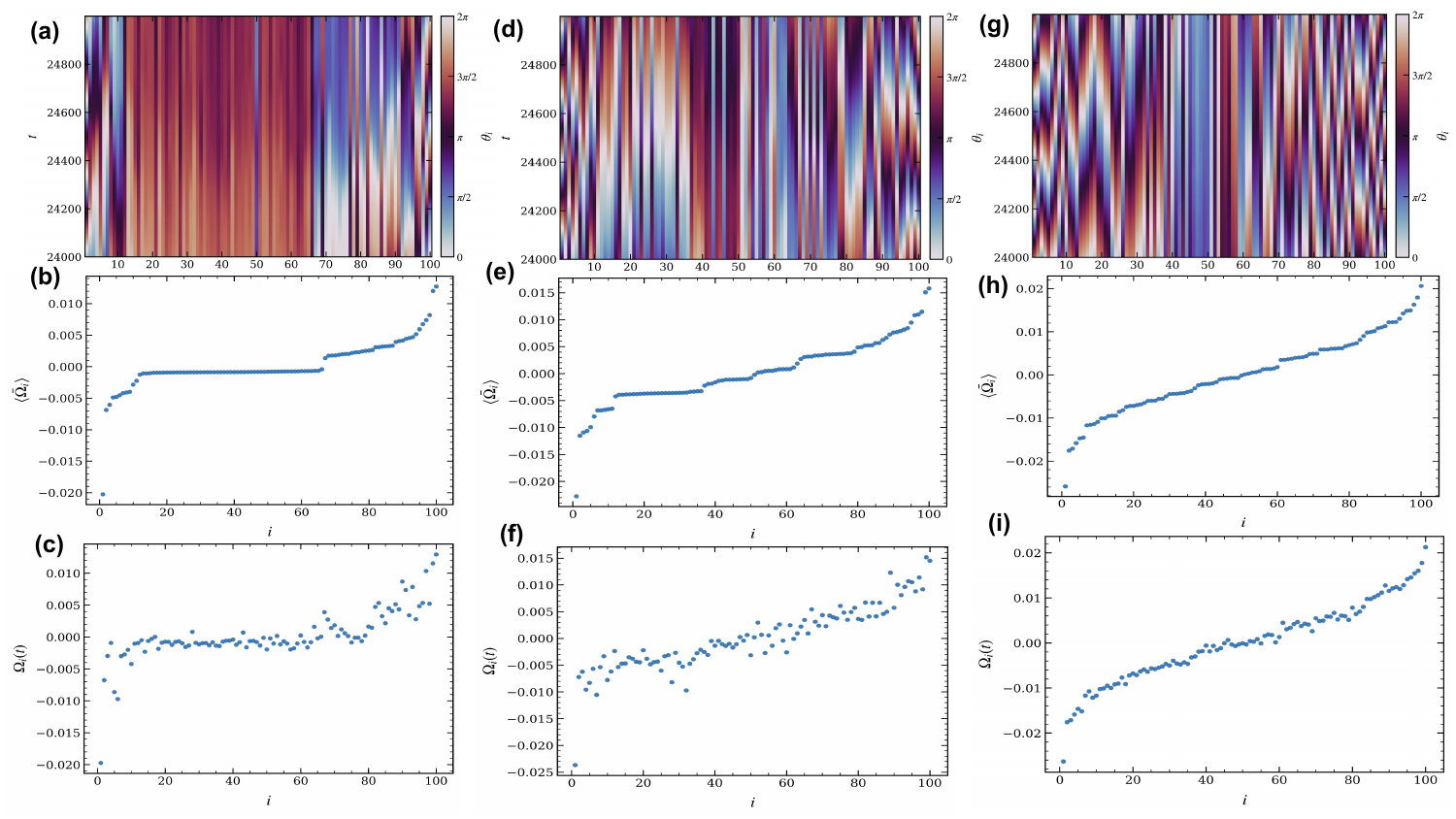}}
 \caption{\textbf{Phase and frequency profiles for a network with a random length distribution.} Phase versus time for all the oscillators $i$ (a, d, g), time-averaged frequency (effective frequency, $\langle \bar \Omega_i \rangle$)  (d, e, h), and instantaneous frequency $\Omega_i(t)$ of each oscillator (g, h, i). (a-c) are for $p=1.15$,  (d-f) are for $p=1.25$, and (g-i) are for $p=1.65$. For all plots, the network parameters remain the same as in Fig.~\ref {Combined_Synchronization_Dynamics}.}
    \label{Random_Lenght_Effective_Frequcny}
\end{figure}

\begin{figure}[t!]
 \centering
\fbox{\includegraphics[width=0.96\textwidth, height=0.56\textwidth]{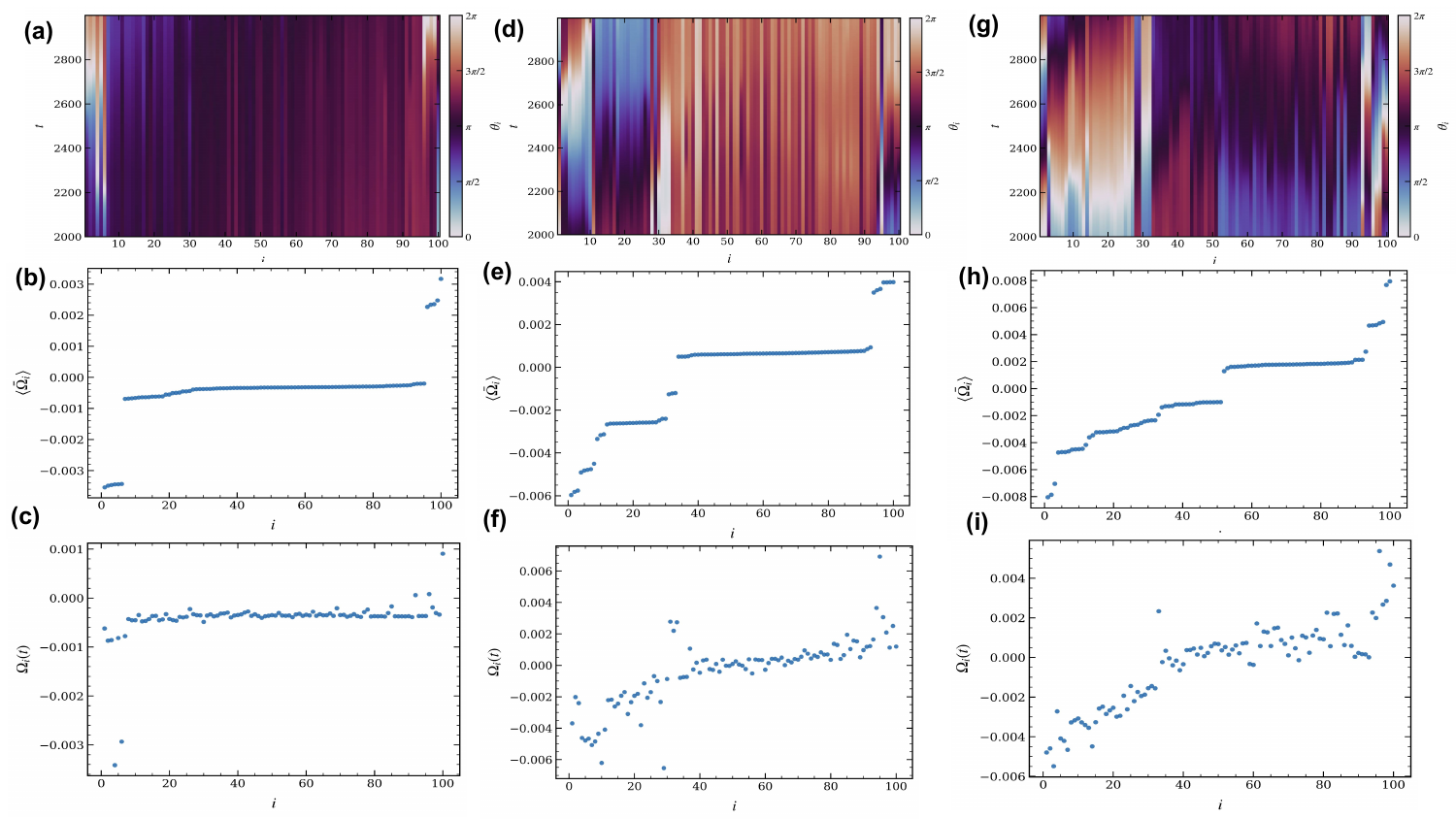}}
 \caption{\textbf{Phase and frequency profiles for a spatial small-world network with a right-skewed link-length distribution}.  Phase versus time for all the oscillators $i$ (a, d, g), time-averaged frequency (effective frequency, $\langle \bar \Omega_i \rangle$)  (d, e, h), and instantaneous frequency $\Omega_i(t)$ of each oscillator (g, h, i).
(a-c) are for $p=1.20$, (d-f) are for $p=1.25$, and (g-i) are for $p=1.30$. For all plots, the network parameters remain the same as in Fig.~\ref {Combined_Synchronization_Dynamics}.}
    \label{Small_World_Effective_Frequcny}
\end{figure}

\noindent So the condition for the existence of the stationary link weights and a globally synchronized state in the star network with equidistant nodes should hold: $|\alpha_i| \geq |\Delta\omega|$. The non-existence of the stationary link weights after the critical adaptation strength indicates the existence of the saddle-node bifurcation, where a stable and unstable fixed points (nodes) annihilate, and the fixed point disappears \cite{strogatzBook}. We will revisit this point when we address the stability of these states. For  power-law adaptation strength ($\alpha_i = \frac{A_{ij}}{d_{ij}^p}$), the above-mentioned condition gives the critical exponent value: 
\begin{equation}
    p_c^i = \frac{\ln\frac{1}{|\Delta\omega|}}{\ln d_i}. 
    \label{criticalp}
\end{equation}
Thus, for a given natural frequency difference between the leaf and the hub nodes, for the equidistant nodes from the hub ($ d_1=d_2$), the $p_{c}$ will be the same for all the links. In contrast, for leaf nodes at different distances from the hub, the critical exponents generally differ, with their values determined by the corresponding distances; therefore, the existence of the stationary states' weights for the different links is different, possibly being the reason for the different leaf nodes to lose synchrony at different adaptation strength values, giving multiple first-order transitions. For a larger network with many links, the change in the synchronization order parameter may depend on the link-length distribution and, as in smaller networks, the stationary link weights and the local synchronization may be valid under a different length-based adaptivity. 

\vspace{0.2 cm}

\noindent {\bf Stability of synchronized, stationary link weight state:} Further, the linear stability analysis is used to study the stability of the state mentioned above. The Jacobian for the state $\mathbf{X}= (\phi_1^*,\phi_2^*,K_1^*,K_2^*)^T$ in block form, can be written as follows:
\begin{equation}
J=
\begin{pmatrix}
J_{\phi\phi} & J_{\phi K}\\
J_{K\phi} & J_{KK}
\label{Jacobian},
\end{pmatrix}
\end{equation}
where $J^*_{\phi \phi}$ corresponds to the Jacobian for the phase difference dynamics, $J^*_{K K}$ for the link weight, and the diagonal terms are for the interaction between phase and the link weight. The expression for this can be found in the appendix section at the end of the draft. The scenario in which the largest eigenvalue ($\Lambda_{\max}$) of $J$ is negative corresponds to a stable synchronized state with stationary link weights. The synchronized state studied is a phase-locked state in which oscillators maintain a constant phase difference, thereby matching exactly the results obtained for the order parameter $R_2$. The order parameter $R_1$ takes higher values only for the positive finite weights \cite{CouplingEffect}. 
In the following sections, we will discuss the results in detail for three-node networks, followed by a numerical analysis of larger networks with random- and power-law-distance distributions.
 
\subsection{{\bf Case 1}: Equal distances: Single step transition to a de-synchronized state}

The equal distance of the leaf nodes from the hub node makes the same learning enhancement factor $\alpha_1=\alpha_2$ for both links. As derived previously, the stationary state for these link weights exists for the same parameter values, $|\Delta \omega| = 0.1$ and the power-law exponent $p$.
Therefore, synchronization is lost for both leaves at the same value of $p_c = 3.32$ in a single step via a saddle-node bifurcation. The link weights for $0\geq  p \leq 3.32$ have four values: two stable and two unstable, indicated by the two solid and two dashed lines in Fig.~\ref{Fig-equal-3nodes} (c). The stable and unstable branches meet at the critical point and then disappear, a classic case of the saddle-node (SN) bifurcation. The phase-difference values simultaneously exhibit the saddle-node bifurcation in Fig.~\ref{Fig-equal-3nodes} (b). Moreover, the largest eigenvalue of the Jacobian given in eq.\eqref{Jacobian} remains negative (inset of Fig.~\ref{Fig-equal-3nodes} (b) exhibits stable synchronized dynamics with the positive steady link weights. 

Numerically, we study the synchronization order parameters $R_1$ and $R_2$ as $p$ increases (decreases) adiabatically (i.e., keeping the final state of one parameter as the initial state of the changed parameter, to avoid sudden changes in dynamics).
We refer to the increasing-$p$ case as the forward sweep and the decreasing-$p$ case as the backward sweep. Tracing the dynamics in both the forward and backward sweeps allows us to observe hysteresis arising from the network topology.
First, we discuss the results for the slow learning case ($\epsilon = 0.01$) in Figs.~\ref{Fig-equal-3nodes} (a-c) in detail. The system (network in schematic) stays synchronized, $R_{1} = R_{2} \approx 1$ up to $p = 3.32$, and then jumps into the de-synchronized state $R_{1} = R_{2} \approx 0.70$. This numerical critical value of $p$ matches the value given by eq.\eqref{criticalp} for $|\Delta \omega| = 0.1$ and $d_1=d_2=2$. 
The dynamics after the SN bifurcation show periodic oscillations of the weights; however, the amplitude remains very small (Fig.~\ref {Fig-equal-3nodes} (c)). The oscillating weights destabilize the globally synchronized state (Fig.\ref{Fig-equal-3nodes}(a)). 
We further trace the dynamics back by reducing the $p$ values and find more dramatic results, as the periodic orbits remain stable beyond the SN bifurcation point up to $p=1.72$, and below it touch the saddle node, exhibiting the classic case of the homoclinic bifurcation (HB) (Figs.~\ref{Fig-equal-3nodes} (c)), and causing hysteresis. Beyond the HB, $R_1$ and $R_2$ behave differently, as the two-cluster state may exist even with negative weights; therefore, $R_2$ takes the highest values, while the global synchronized state remains stable only for positive link weights; therefore, $R_1$ takes the minimum value (Fig.\ref{Fig-equal-3nodes}(a)). 
Note that in the star network case, the leaf nodes are not connected and are not updated per our model, since we consider exact intrinsic frequencies for them; therefore, they maintain synchronization irrespective of changes in any parameter value, contributing to the $33\%$ value of the order parameter. 
 These results remain qualitatively/quantitatively the same, irrespective of the size of the star network, given that the frequency mismatch and distance between the hub and the leaf nodes remain the same as in the small star network discussed in detail here. 

\noindent Further, we change the learning rate ($\varepsilon$) to study its impact on dynamics (Fig.\ref{Fig-equal-3nodes}(d-i)). We find that the critical value of $p$ at which SN bifurcation occurs does not depend on $\varepsilon$; however, the periodic orbit after SN bifurcation depends on the learning rate and has higher amplitude for higher $\varepsilon$ values. Moreover, in the backward sweep, at a higher learning rate, the periodic branch exactly collapse at the critical $p$ value for the forward SN bifurcation, reflecting the existence of the global SN bifurcation of the limit cycles. Correspondingly, the synchronization order parameter $R_2$ changes discontinuously at the same $p$ values as in the forward case, displaying no hysteresis. Whereas, whether $R_1$ traces back to the globally synchronized state or not when reversing the dynamics is sensitive to the initial condition; for a different reversing value of $p$ as in (Fig.~\ref{fig:Appendix_Fig1}(a,d)), the dynamics may settle to the positive value of the stationary weights stabilizing the global synchrony.

\subsection{{\bf Case 2}: Unequal distances: Multiple-step transition to a de-synchronized state}
In a more realistic case, the nodes in space will not be at equal distances; to account for this, we consider a small star network with the leaf nodes at different distances from the hub. Fig.~\ref{Figure-3nodes-unequal} shows how the system's dynamics behave in such a case, with Leaf $2$ farther away ($d_2 = 3$) than Leaf $1$ ($d_1=2$). Hence, the link connecting the farther leaf node to the hub adapts more weakly than the link connecting the closer leaf node to the hub, and all leaf nodes do not lose synchrony with the hub node at once, leading to the two-step transition to desynchronization, as demonstrated in Fig.~\ref{Figure-3nodes-unequal}(a). Both leaves stay phase-locked with the hub up to $p = 2.10$; after that point, synchrony of Leaf 2 with the hub node breaks away, reflected in $R_1$ value falling from $1- 0.7.$ $\text{Leaf}_1$. Whereas the node which is closer to the hub node stays locked with the hub node up to $p=2.929$; above this value, both leaves start drifting, suppressing the global synchronization, shown by the drop in $R_1$ from $0.07$ to $0.53$ (Fig.~\ref{Figure-3nodes-unequal} (a)). The analytical calculations explained above match the discrete transition in the synchronization order parameter at $p=2.10$; this is the $p$ value above which the stationary weights for the longer link cease to exist, and the weights start to oscillate. Such a SN bifurcation is shown for the phase difference in Fig~\ref{Figure-3nodes-unequal}(b) and for the weights in Fig~\ref{Figure-3nodes-unequal}(c). The inset in the Fig.~\ref {Figure-3nodes-unequal} (b) plots the largest eigenvalue of the Jacobian for the phase-locked, stationary link-weight states, and reflects that this state remains stable for $p\leq2.10$. Above this $p$ value, this state does not exist. However, the possibility of the stationary weights for the shorter link remains up to a higher $p=3.32$ value, but it does show weak oscillations (Fig~\ref{Figure-3nodes-unequal}(e)). In contrast, the longer link weight shows faster oscillations, with values alternating between positive and negative. These oscillations are stable (Fig~\ref{Figure-3nodes-unequal}(c)). This state corresponds to the cluster-synchronized state, where leaf1 remains locked with the hub nodes, whereas leaf2 does not.  For a higher values of $p>2.929$ the stable periodic orbits do not exist for both the links, and the phase space becomes toroidal and dense  (Fig.~\ref{Figure-3nodes-unequal} (f)),  as both the coupling oscillates around zero value. 

\begin{figure}
    \centering
    \includegraphics[width=0.7\linewidth]{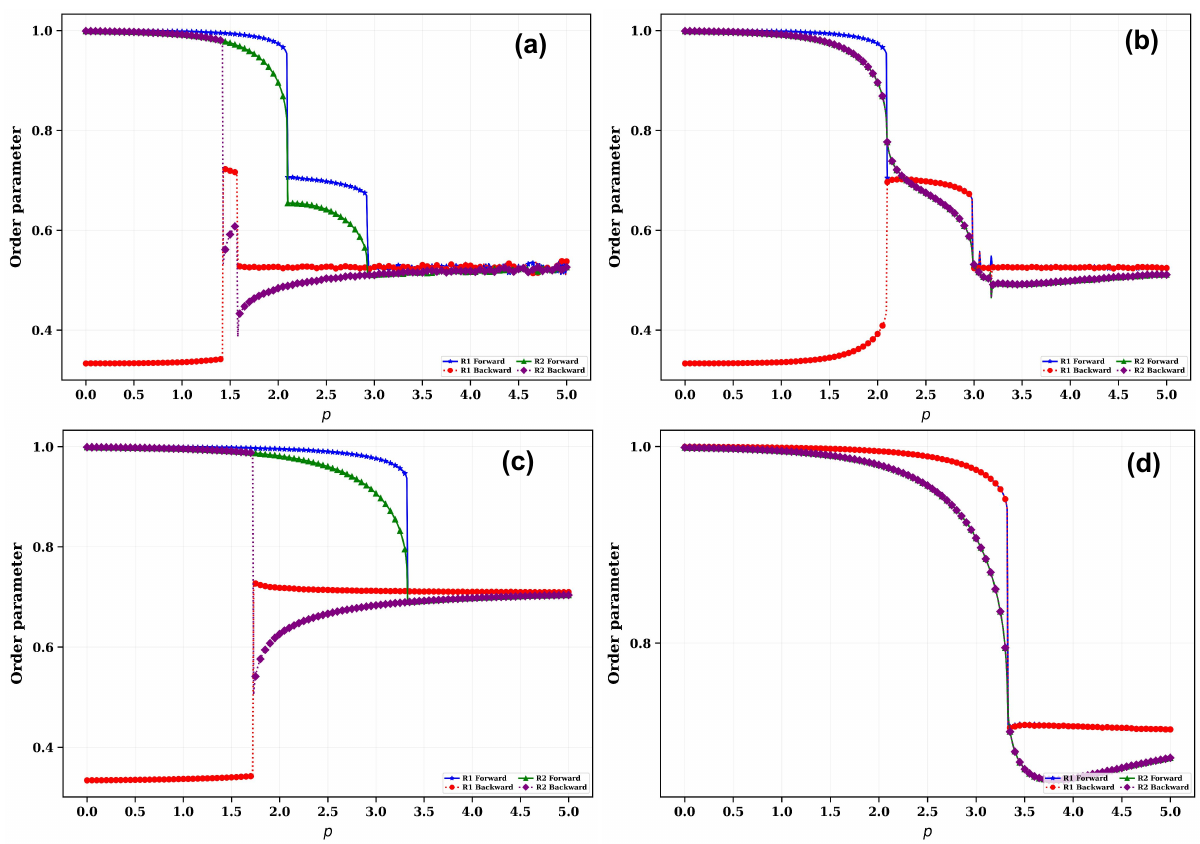}
    \caption{\textbf{Synchronization dynamics of a three-node star network.} (a,b) Show the network dynamics for the unequal-distance case, while (c,d) show the corresponding results for the equal-distance case. The other dynamics parameter remain same as described in Figs.~\ref{Fig-equal-3nodes} and ~\ref{Figure-3nodes-unequal}. }
    \label{fig:Appendix_Fig1}
\end{figure}

\noindent Furthermore, as discussed analytically, the learning rate does not affect the critical transition from global synchronization to desynchronization. For the fast learning rate $\varepsilon = 0.1$, the transition to desynchronization occurs at the same critical value of $p=2.10$ (Fig.~\ref{Figure-3nodes-unequal}(d, g). Both the leaves stay locked with the hub up to $p=2.10$, after which the farther node loses synchrony, and the closer remains synchronized up to $p = 2.981$, for which the stable periodic orbits do exist (Fig.~\ref{Figure-3nodes-unequal}(g).  Moreover, the reducing $p$ from the highest value studied adiabatically, gives similar results as discussed for the equal link length case, for the slow learning $R_2$ shows hysteresis, which is due to the existence of the stable periodic oscillations for the reversing case up a lower values of $p=1.43$ (Fig.~\ref{Figure-3nodes-unequal}(c)) until HB, whereas for the fast learning such a hysteresis does not exist, as the limit-cycles for the weights merge with the fixed point at the exact point, as in the forward direction at $p=2.1$ (Fig.~\ref{Figure-3nodes-unequal}(c)), again the classic case of the global bifurcation of the limit cycles. The order parameter $R_1$ in this case also shows the dependence on the $p$ value at which the dynamics are reversed, for both the slow and the fast learning (Figs.~\ref{Figure-3nodes-unequal}(a, d) and ~\ref{fig:Appendix_Fig1}). 
\vspace{0.2 cm}

\noindent {\bf Spectral analysis of the time series for the weak adaptation:}
\noindent Fig.~\ref {Figure-3nodes-unequal} (c) shows that, after the SN bifurcation, equal link lengths yield stable periodic orbits up to $p=4$, for which we studied the dynamics; however, the unequal case shows stable periodic orbits only up to $p=2.929$. To investigate the dynamics for $p>2.93$, we study the spectra of the time series of link strength ($K_1$ and $K_2$) using the fast Fourier transform (FFT) with the Python module. We find that the Spectra of periodic orbits in the equal link case exhibit the expected well-defined peaks, with a fundamental peak and its harmonics (Figs.~\ref{Fig-Power_Spectra} (a, b), confirming the periodic link strength dynamics. For the unequal case, after SN bifurcation ( transition from global synchronization to cluster synchronization), when one of the weights oscillates around zero while the other changes very slowly (Figs.~\ref{Figure-3nodes-unequal}(e), the spectra give a prominent peak and its harmonics (Figs.~\ref{Fig-Power_Spectra} (c, d), indicating the periodic dynamics, which again matches the stable periodic orbits found in this range (Fig.~\ref{Figure-3nodes-unequal}(c)). However, for $p=3.5$, for which the stable periodic orbits do not exist (Fig.~\ref{Figure-3nodes-unequal}(c)), the spectra show the existence of the sidebands of the fundamental peaks and their harmonics, showing the existence of more complex dynamics than the periodic dynamics (Figs.~\ref{Fig-Power_Spectra} (e, f).

\subsubsection{DDA in larger Networks:}
Further, we investigate the above-discussed results for larger networks with different topologies. For that, we consider the oscillators uniformly distributed in the three-dimensional unit cube, as discussed in the model section. We connect the nodes using two schemes, (i) {\bf random network:} The nodes are connected randomly with probability $P$ ($P_{\mathrm{link}}=\langle k\rangle/(N-1)$, where $\langle k\rangle = 8.0$ ), therefore the link length distribution is symmetric gaussian like (Fig.~ \ref {Combined_Synchronization_Dynamics} (a)), and (ii) {Spatial Small-world network:} the closer nodes are given higher probability of connection ($P_{ij} \propto d_{ij}^{-\beta}$ with $\beta =2$), thereby giving right skewed length distribution (Fig.~\ref{Combined_Synchronization_Dynamics}(d)).  We study synchronization in the largest connected component of the network, ensuring that the studied networks have the same size and link density.
In both cases, we study the effect of the distance exponent $p$ on the system's synchronization dynamics. 
 
\noindent The larger networks exhibit global synchronization at a higher coupling value; therefore, we evolve the dynamics with $C=4$, at which point global synchronization is achieved without learning. We increase $p$ from $0$ in the forward direction adiabatically and compute the order parameters $R_1$ and $R_2$, as previously done for the small networks. The larger networks correspond to the heterogeneous link lengths. They therefore are close to the unequal case studied above, exhibiting multiple discrete jumps in the order parameters as $p$ increases above the value $1.05$ to a desynchronized state where the order parameter takes the minimum value $0.2$ Fig.~\ref{Combined_Synchronization_Dynamics}(b, c). However, unlike the low-learning unequal case, for the larger networks $R_2$ traces back itself irrespective of the learning rate (Fig.~\ref{Combined_Synchronization_Dynamics}(c, f)), hence not showing hysteresis, suggesting that a similar global bifurcation of the limit cycles occurs here as well. Whereas $R_1$ does not trace back to the forward value and exhibits hysteresis in Fig.~\ref{Combined_Synchronization_Dynamics}(b), showing that once the weights start oscillating with changing sign between positive and negative, a globally synchronized state is not possible. Moreover, the learning rate has no significant impact on the route to desynchronization in larger networks either. 
 
\noindent The spatial small-world networks also exhibit a discrete jump in the order parameter as $p$ increases; however, the value is higher than that of the random networks. Now it happens at $p=1.15$. While tracing back exhibits the same trend as for the random case, $R_2$ traces back itself, showing no hysteresis, whereas $R_1$ does not trace back itself Fig.\ref{Combined_Synchronization_Dynamics} (e,f). 

\subsubsection{Route from synchronization to desynchronization :}
In the larger networks, we study how the phase locking that corresponds to the frequency synchronization changes in the transition regimes, and find that the Route to desynchronization is not gradual; the nodes do not gradually keep moving out of the leading synchronized cluster. Instead, they form weakly synchronized groups, in which, although the instantaneous frequencies remain different, their time-averaged frequencies synchronize (see Fig.~\ref{Combined_Synchronization_Dynamics}).
In the random networks at $p=1.15$, just after the transition point, oscillators that share the same effective frequency form the cluster with the same averaged frequencies  Fig.~\ref{Random_Lenght_Effective_Frequcny}(b), but different instantaneous frequency and phase values Fig.~\ref{Random_Lenght_Effective_Frequcny}(a,c). As $p$ increases, more such clusters emerge by breaking the larger clusters, showing a staircase-like structure in the effective frequency. Near the incoherent state $p=1.65$, the plateau of the effective frequency becomes smaller, and the frequency spread becomes almost continuous (Fig.~\ref {Random_Lenght_Effective_Frequcny} (h). The spatial small world network also shows the same behavior: near the transition point $p=1.2$, almost all the oscillators belong to the same cluster with the same effective frequency, with some lying outside the cluster (see Fig.~\ref{Small_World_Effective_Frequcny}(b), but for a higher values $p=1.25$ and $p=1.35$, the cluster splits into more small clusters of the same effective frequency Fig.~\ref{Small_World_Effective_Frequcny}(e, h), and in all this three cases instantaneous frequency and phase time within the effective frequency cluster showing scattered Fig~\ref{Small_World_Effective_Frequcny}(c,f, i) and (a,d,g). There is a difference in cluster patterns between the spatial small-world network and the random network; the separation between clusters in this case is steeper, reflecting the distinct dynamics afforded by their different length distributions. Such a case, in which the coupled oscillators form stair-like clusters, with every oscillator in a cluster sharing the same effective frequency but differing in their phase and instantaneous frequency, is referred to as the Bellerophon state \cite{bullerophonestate}.

\section{Conclusions}
\label{sec:conclusion}
We study the impact of the DDA on the dynamics of coupled oscillators, motivated by the fact that, in a more general scenario, the adaptation between the oscillators must depend on their spatial separation; for example, in the case of the brain and traffic, the connection/comminication strength may depend on the spatial distance between neurons/vehicles \cite{V2VConnection}. We find that a change in the adaptation strength induces a transition from the synchronized to the desynchronized state via a discrete jump in the order parameter, commonly known as explosive synchronization \cite{explosiveSynBocalleti, HetrogeneousNucleation, EmergrntExplosive}. This transition may be single- or multi-step, depending on the link-length distribution. For equal link lengths, the transition remains single-step. Moreover, we find that this transition is associated with a saddle-node bifurcation of the link weights,  
when the adaptive dynamics ceases to have stationary link weights and creates oscillations in the link weights. The unequal link length may give rise to multiple such jumps in the order parameter as the adaptation strength decreases. The very weak adaptation strengths may give rise to non-periodic dynamics, when the system becomes sensitive to the initial condition. The emergence of non-periodic dynamics due to weak coupling has previously been observed \cite{FFTBifurcation} and aligns with our results, as a weak adaptation strength corresponds to a weak coupling. 
Moreover, a transition from the desynchronized to the synchronized state may occur via global bifurcation of the limit cycles or a harder-to-find scheme involving homoclinic bifurcation, in which the limit cycles touch the saddle point depending on the learning rate. Previously, in non-adaptive oscillators, the Hopf bifurcation, in which fixed points lose stability without disappearing and limit cycles emerge as parameters change, was found to be associated with such extreme transitions \cite{ExtremeSynchronization, Distnace_Dependent_Conenctivity,pietrasfirstorder}.

\noindent The two cluster states exhibit hysteresis over a range of adaptation strengths but are recoverable at higher adaptation strengths by reversing the parameters. However, global synchronization may never be achievable again if the system experiences very low adaptation strength, causing the weights to oscillate around zero. The larger networks tend to follow a similar transition from synchronization to desynchronization; however, now the transition takes one more dynamically rich state of the oscillators, forming stair-like synchronized averaged frequency clusters, where within the cluster the instantaneous frequencies and the phases of the oscillators remain desynchronized, in the literature called the Bellerophon state. Overall, we show that desynchronization or clustered states in adaptive networks can arise via a saddle-node bifurcation, in which regaining global synchronization may become infeasible as links start to oscillate, whereas the cluster states remain feasible. The length distribution plays a role in the transition. A spatial small-world network may exhibit synchronization at a lower adaptation strength than a random network, showing more robust synchronous dynamics. Future directions include developing strategies to regain global synchronization after the system accidentally enters an oscillating link-weight state, especially for systems, such as traffic systems, that require global synchrony. 

\noindent \section*{Acknowledgment} 
\noindent AS thanks the Department of Science and Technology (DST), Government of India, for their financial support through the DST INSPIRE Faculty grant (IFA-21-PH-276). All the authors are thankful to IISER Tirupati for providing the necessary infrastructure and the High-Performance Computing (HPC) facility.

\section{Appendix}
{\bf Element of the Jacobian Matrix for the Synchronized state with the steady link weights mentioned in eq.\eqref{Jacobian}:}
\begin{equation}
J_{\phi\phi}=
\begin{pmatrix}
-\dfrac{3C}{2}K_{1}\cos\phi_1
&
-\dfrac{C}{2}K_{2}\cos\phi_2
\\[5pt]
-\dfrac{C}{2}K_{1}\cos\phi_1
&
-\dfrac{3C}{2}K_{2}\cos\phi_2
\end{pmatrix},
\end{equation}
\begin{equation}
J_{\phi K}=
\begin{pmatrix}
-\dfrac{3C}{2}\sin\phi_1^*
&
-\dfrac{C}{2}\sin\phi_2^*
\\[5pt]
-\dfrac{C}{2}\sin\phi_1^*
&
-\dfrac{3C}{2}\sin\phi_2^*
\end{pmatrix}.
\end{equation}
\begin{equation}
J_{K\phi}=
\begin{pmatrix}
-\epsilon\beta_1\sin\phi_1^* & 0\\
0 & -\epsilon\beta_2\sin\phi_2^*
\end{pmatrix},
\qquad
\text{and}\; J_{KK}=-\epsilon I_2,
\end{equation}
where $\beta_i=a/d_i^p$ and $I_2$ is the $2\times2$ identity matrix.

\bibliographystyle{unsrt}
\bibliography{references}

\end{document}